\documentclass[journal=jpclcd,manuscript=letter]{achemso}
\usepackage{graphicx}
\usepackage{booktabs}
\usepackage{longtable}
\usepackage{bm}
\usepackage{amsmath}
\usepackage[colorlinks=true,linkcolor=blue,citecolor=blue,urlcolor=blue]{hyperref}
\setkeys{acs}{maxauthors=10}

\newcommand{\nmetals}{39,966}
\newcommand{\kF}{\mathbf{k}}
\newcommand{\EF}{E_F}
\newenvironment{ruledtabular}{\begin{center}}{\end{center}}
\newcommand{\fsurl}{\url{https://atomgpt.org/fermisurf}}
\makeatletter\renewcommand*\acs@abstract@extras{\par\medskip}\makeatother
\usepackage{etoolbox}
\makeatletter
\AtBeginDocument{%
  \patchcmd{\maketitle}{\acs@maketitle@extras\newpage}{\acs@maketitle@extras}{}{}%
  \ifdefined\HyOrg@maketitle
    \patchcmd{\HyOrg@maketitle}{\acs@maketitle@extras\newpage}%
      {\acs@maketitle@extras}{}{}%
  \fi}
\makeatother

\title{Fermisurf: A Large-Scale First-Principles Database, Open-Source
Tools, and Machine-Learning Models for Fermi Surfaces}

\author{Seojun Kwon}
\affiliation{Department of Materials Science and Engineering, Johns Hopkins
University, Baltimore, MD 21218, USA}
\alsoaffiliation{Department of Chemical and Biomolecular Engineering, Johns
Hopkins University, Baltimore, MD 21218, USA}
\author{Kamal Choudhary}
\email{kchoudh2@jhu.edu}
\affiliation{Department of Materials Science and Engineering, Johns Hopkins
University, Baltimore, MD 21218, USA}
\alsoaffiliation{Department of Electrical and Computer Engineering, Johns
Hopkins University, Baltimore, MD 21218, USA}

\begin{document}

\begin{abstract}
The Fermi surface controls the transport, thermodynamic,
superconducting, and topological properties of metals, yet it is known experimentally for
only a few hundred of them. We present Fermisurf, a database,
open-source tools, and machine-learning models for Fermi surfaces. The database, FermisurfDB, contains
123,214 per-band Fermi surfaces for \nmetals{} metals computed from JARVIS-DFT,
with the density of states, plasma energy, Fermi velocity, electron or
hole character, de~Haas-van~Alphen (dHvA) orbits with band masses, and
sheet topology of every metal. For 43 dHvA orbits of 8 elements and 7
compounds the median deviation from experiment is 5\%. Fermi-surface topology
follows crystal symmetry, and open sheets go with stronger electron-phonon
coupling, largely through a higher density of states. An atomistic line
graph neural network (ALIGNN) predicts the density of states, plasma
energy, and Fermi velocity from the structure with errors two to three
times below their spread.
The code is available at
\url{https://github.com/atomgptlab/fermisurf}, and the database and an
interactive app at \url{https://atomgpt.org/fermisurf}.
\end{abstract}

The Fermi surface, the constant-energy surface at the Fermi level $\EF$ in
reciprocal space, has been called ``the face of a
metal''~\cite{lifshitz1980}: it determines most low-energy properties of a
metal~\cite{ashcroft1976,kittel2004,dugdale2016}. The conductivity, Hall
effect, and magnetoresistance follow from the velocities and curvature of
the states on it, the electronic specific heat from the density of states
$N(\EF)$, and superconducting and density-wave instabilities from which
parts of it are available for pairing and
scattering~\cite{mcmillan1968,allen1975,giustino2017,gruner1988,johannes2008}.
In topological semimetals, Fermi pockets enclose Weyl or Dirac points,
whose Berry phase appears in quantum oscillations and transport~\cite{armitage2018,choudhary2019spillage,choudhary2020spillage2d,choudhary2021spillagemag}.
Parallel (nested) sheets produce spin-density waves and soft phonons, as in
chromium~\cite{lomer1962,chan1973,fawcett1988}; nearly two-dimensional,
nested sheets are characteristic of the cuprate
superconductors~\cite{pickett1989}; the coexistence of two- and
three-dimensional sheets with different coupling gives MgB$_2$ its two
superconducting
gaps~\cite{nagamatsu2001,iavarone2002,choi2002,choi2002prb}; and in
YNi$_2$B$_2$C the gap varies over the Fermi surface and is smallest near
the nesting
vector~\cite{martinez2003,izawa2002,watanabe2004,baba2010,kawamura2017}.
The Fermi surface of compressed H$_3$S, superconducting above
200~K~\cite{drozdov2015,duan2014}, has become a standard example for such
analyses~\cite{kawamura2019}. Fermi-surface and
spin-texture analyses also guide the search for thermoelectrics with many
band pockets~\cite{park2020} and for spin-orbit materials for dark-matter
detection~\cite{inzani2021}.
Quantum oscillations measure the Fermi surface most precisely: by the
Onsager relation, a de~Haas-van~Alphen (dHvA) frequency
$F=(\hbar/2\pi e)A_{\mathrm{ext}}$ gives an extremal cross-section of the
Fermi surface, and the temperature dependence of the amplitude gives the
cyclotron mass~\cite{onsager1952,lifshitz1956,shoenberg1984}. Such
measurements require clean single crystals, low temperatures, and high
fields. Complete experimental Fermi surfaces therefore exist only for the
elements and a limited set of
compounds~\cite{shoenberg1962,halse1969,anderson1970,yelland2002,carrington2003,hicks2012}.
Density functional theory (DFT)~\cite{hohenberg1964,kohn1965} calculations
with plane-wave codes such as VASP~\cite{kresse1996,kresse1996cms},
Quantum ESPRESSO~\cite{giannozzi2009,giannozzi2017}, and
CASTEP~\cite{segall2002,clark2005} or integrated platforms
such as QuantumATK~\cite{smidstrup2020}, combined with Fourier or Wannier
interpolation~\cite{pickett1988,madsen2018,marzari2012,souza2001}, are
routinely used to interpret these experiments. Dedicated programs
visualize the resulting Fermi surfaces, including
XCrySDen~\cite{kokalj1999,kokalj2003}, VESTA~\cite{momma2011},
FermiSurfer~\cite{kawamura2019}, PyProcar~\cite{herath2020}, and
IFermi~\cite{ganose2021}, and SKEAF extracts dHvA frequencies from
them~\cite{rourke2012}; FermiSurfer, for example, can color the Fermi
surface by the superconducting gap obtained from superconducting density
functional theory~\cite{luders2005,kawamura2017}. These tools, however, are
applied one material at a time. High-throughput
databases~\cite{jain2013,curtarolo2012,saal2013,draxl2019,choudhary2020,choudhary2018optics,choudhary2025jarvis}
contain band structures of tens of thousands of metals, yet no Fermi
surfaces, and the reference Fermi surfaces that exist, such as the
Korringa-Kohn-Rostoker (KKR) Green's-function~\cite{ebert2011} surfaces of
the Fermi Surface Explorer of the Helmholtz-Zentrum Dresden-Rossendorf
(HZDR)~\cite{hzdr}, cover the elements.

Here we present Fermisurf, a first-principles database, open-source
tools, and machine-learning models for Fermi surfaces. The database, FermisurfDB, contains Fermi surfaces
and Fermi-surface descriptors for \nmetals{} metals from
JARVIS-DFT~\cite{choudhary2020,choudhary2018optics,choudhary2025jarvis}.
The tools are the \texttt{fermisurf} Python package, which computes
per-band Fermi surfaces and descriptors from a VASP \texttt{vasprun.xml}
file, and an interactive web application at \fsurl{}. The application is
part of AtomGPT.org, an open-access platform that hosts web applications,
machine-learning models~\cite{choudhary2025diffractgpt},
and AI agents for materials design~\cite{lee2026agapi,choudhary2026tools}.
It displays every database entry and computes Fermi surfaces of new
structures with the SlaKoNet tight-binding model~\cite{choudhary2025slakonet}
and with the JARVIS Wannier
tight-binding Hamiltonians~\cite{garrity2021wannier}. We validate the
workflow numerically and benchmark it against experiment for elements and
compounds. Because the database is large and uniform, it can also be used to
train machine-learning models; we show that gradient-boosting and ALIGNN
graph-neural-network~\cite{choudhary2021alignn} models predict three
Fermi-surface descriptors directly from the crystal structure, without a DFT
calculation.

\begin{figure}
\centering
\includegraphics[width=\linewidth]{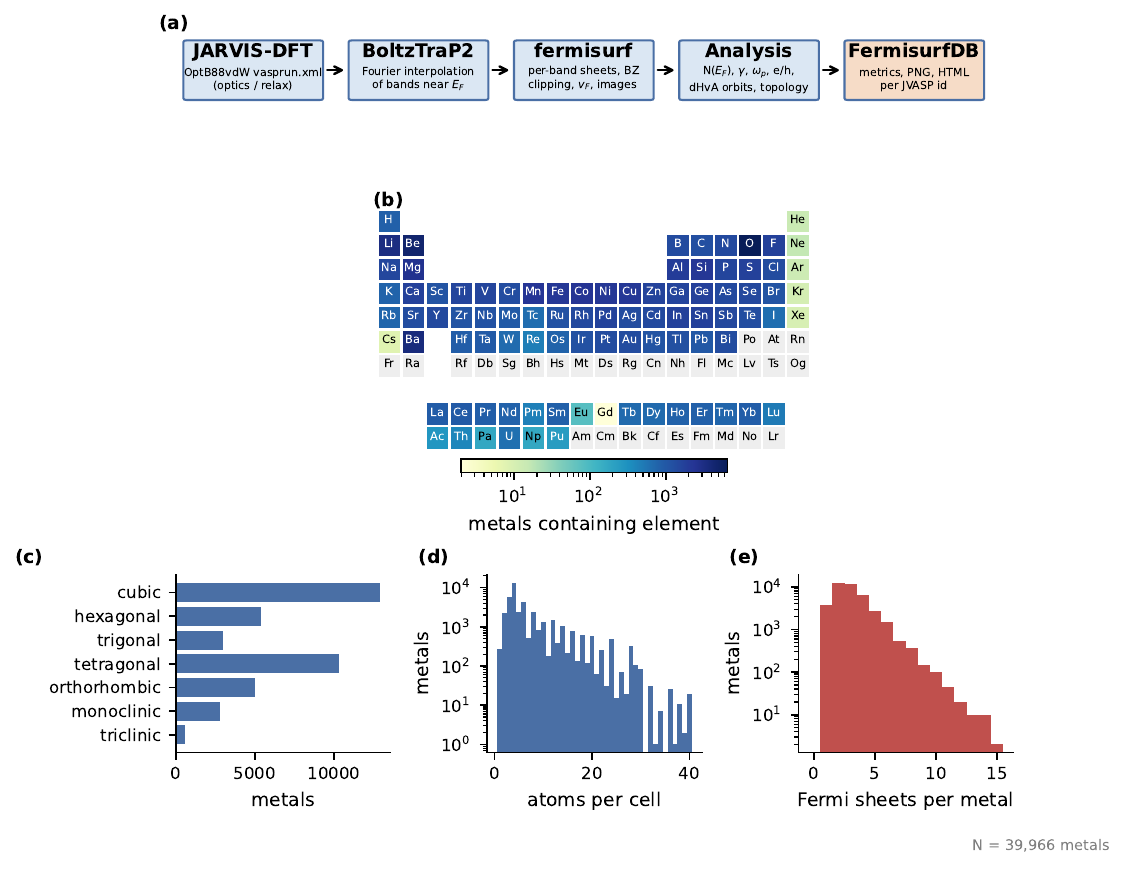}
\caption{FermisurfDB overview. (a) Workflow. (b) Number of metals containing
each element. (c) Crystal systems. (d) Atoms per cell. (e) Fermi sheets per
metal.}
\label{fig:overview}
\end{figure}

Figure~\ref{fig:overview}(a) summarizes the workflow (details at the end of
this Letter and in the Supporting Information). For each metal, the OptB88vdW~\cite{klimes2010} band energies of
the JARVIS-DFT calculation are Fourier-interpolated with
BoltzTraP2~\cite{madsen2018}, every Fermi sheet is extracted by marching
cubes~\cite{lorensen1987,vanderwalt2014} and clipped to the first
Brillouin zone, and surface integrals give the density of states
$N(\EF)$, the bare Sommerfeld coefficient
$\gamma_{\mathrm{band}}=(\pi^2k_B^2/3)N(\EF)$, the Drude plasma energy
$\hbar\omega_p$, and the mean Fermi velocity $v_F$. Each sheet is labelled
electron- or hole-like, its dHvA extremal orbits and band masses are found
for three field directions, and its topology is classified from the
periodic connectivity of the occupied and empty regions as a closed
\emph{pocket}, a \emph{tube} open along one direction, a \emph{slab} open
along two, or a \emph{network} open along all three. These classes follow the
classical division of Fermi surfaces into closed and open sheets by the
number of directions in which a sheet is open~\cite{lifshitz1960,lifshitz1980},
which IFermi reports as a dimensionality from 0D to 3D~\cite{ganose2021}.
A metal is labelled by its most connected sheet.

\begin{figure}
\centering
\includegraphics[width=\linewidth]{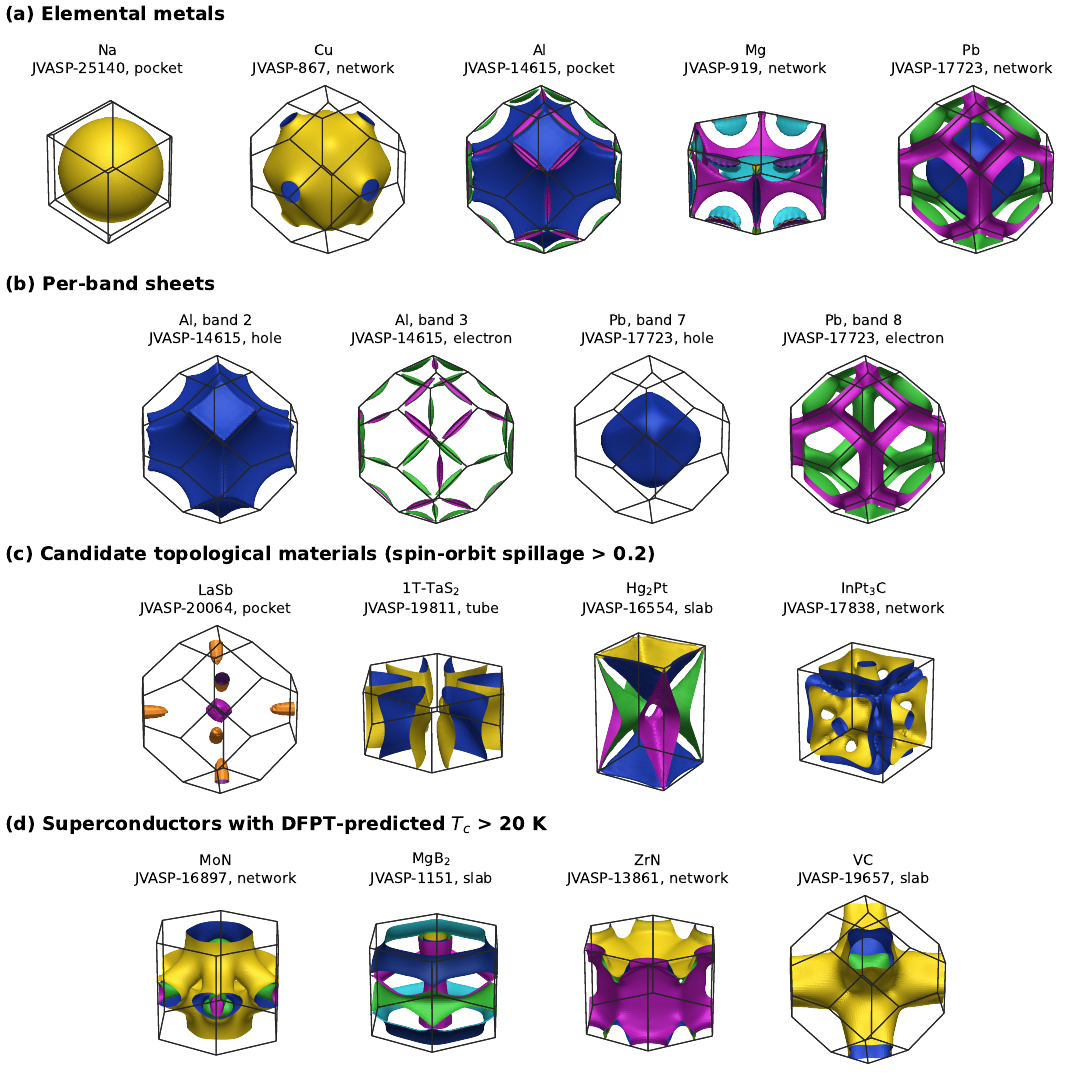}
\caption{Fermi surfaces from FermisurfDB. (a) Elemental metals. (b)
Separate band sheets of Al and Pb, in the colors used in (a). (c)
Experimentally known candidate topological metals (spin-orbit spillage
above 0.2~\cite{choudhary2019spillage,choudhary2020spillage2d,choudhary2021spillagemag}) whose most connected sheet is a
pocket, tube, slab, or network; spillage indicates band inversion and is a
screening criterion, and the surfaces shown are computed without spin-orbit
coupling. (d) Metals with a DFPT-predicted $T_c$
above 20~K in ref~\citenum{choudhary2022}. Labels in (a), (c), and (d) give the topology
class of the most connected sheet; labels in (b) give the carrier type. Each sheet is light on the side facing empty
states and dark on the occupied side; black lines show the first
Brillouin zone. Interactive versions are available at \fsurl{}.}
\label{fig:gallery}
\end{figure}

The database contains \nmetals{} metals with 123,214 Fermi sheets (58,964
electron-like and 64,250 hole-like), 89 elements, and all seven crystal
systems [Figure~\ref{fig:overview}(b-e)]; 9,376 metals (23\%) are linked
to Inorganic Crystal Structure Database (ICSD) entries and are thus
experimentally known, and 28,730 have a negative formation energy. The median metal has four atoms per cell
and three sheets. Figure~\ref{fig:gallery} shows examples rendered with the
same convention used in the database: each sheet is light on the side
facing empty states and dark on the occupied side, so electron sheets look
light and hole sheets dark from outside. The elements reproduce the
textbook surfaces~\cite{ashcroft1976}: the sphere of Na, the necks of Cu,
and the multi-sheet surfaces of Al, Mg, and Pb. Because every band is stored
separately, each multi-sheet surface can be taken apart
[Figure~\ref{fig:gallery}(b)]: in Al the second band gives the large hole
surface and the third band the small electron rings, and in Pb the
second-zone hole pocket and the third-zone electron network (bands 7 and 8,
because the Pb calculation includes the $5d$ semicore states).
Figure~\ref{fig:gallery}(c) illustrates the four topology classes with
experimentally known metals that are also candidate topological materials,
with a spin-orbit spillage above 0.2 in
JARVIS-DFT~\cite{choudhary2019spillage,choudhary2020spillage2d,choudhary2021spillagemag}.
Spillage signals band inversion and serves as a screen, not a topological
classification, and the surfaces are computed without spin-orbit coupling.
The examples are the electron and hole pockets of the semimetal LaSb, whose
nontrivial topology is disputed~\cite{zeng2016}, the open tubes of
undistorted 1T-TaS$_2$ (its low-temperature commensurate charge-density-wave
phase is insulating), the slabs of Hg$_2$Pt, and the network of the
antiperovskite InPt$_3$C.

Before comparing with experiment we validated the workflow numerically
(Supporting Information, Tables~S1-S3). Against an earlier implementation
based on IFermi~\cite{ganose2021} and pymatgen~\cite{ong2013}, the sheet
areas of 201 sheets in 69 metals agree to a median relative difference of
$3\times10^{-7}$ and $N(\EF)$, $\omega_p$, and $v_F$ to about $10^{-4}$,
with identical electron or hole types and dHvA orbits. As an independent
check of the interpolation, $N(\EF)$ agrees with the total density of
states that VASP writes from the same calculation for 36 randomly chosen
compounds without systematic bias (median signed difference 0.1\%,
Spearman correlation 0.97), with a median absolute difference of 10\% that
comes mainly from sharp DOS peaks at $\EF$, which the broadened VASP DOS
averages out [Figure~\ref{fig:robustness}(c)]. Increasing the interpolation factor from the
production value 5 to 12 changes $N(\EF)$ by at most 1.1\% for eight
benchmark elements and by a median of 1.0\% (5.3\% at the 90th percentile)
for the 36 compounds [Figure~\ref{fig:robustness}(d)], and leaves the
topology class of every sheet unchanged. We therefore assign the integrated descriptors an interpolation uncertainty of
about 1\% for elements and 5\% for typical compounds. These tests probe the
interpolation of a given DFT mesh, not the convergence of the DFT mesh
itself; pockets smaller than the mesh spacing can be missed.

\begin{figure}
\centering
\includegraphics[width=\linewidth]{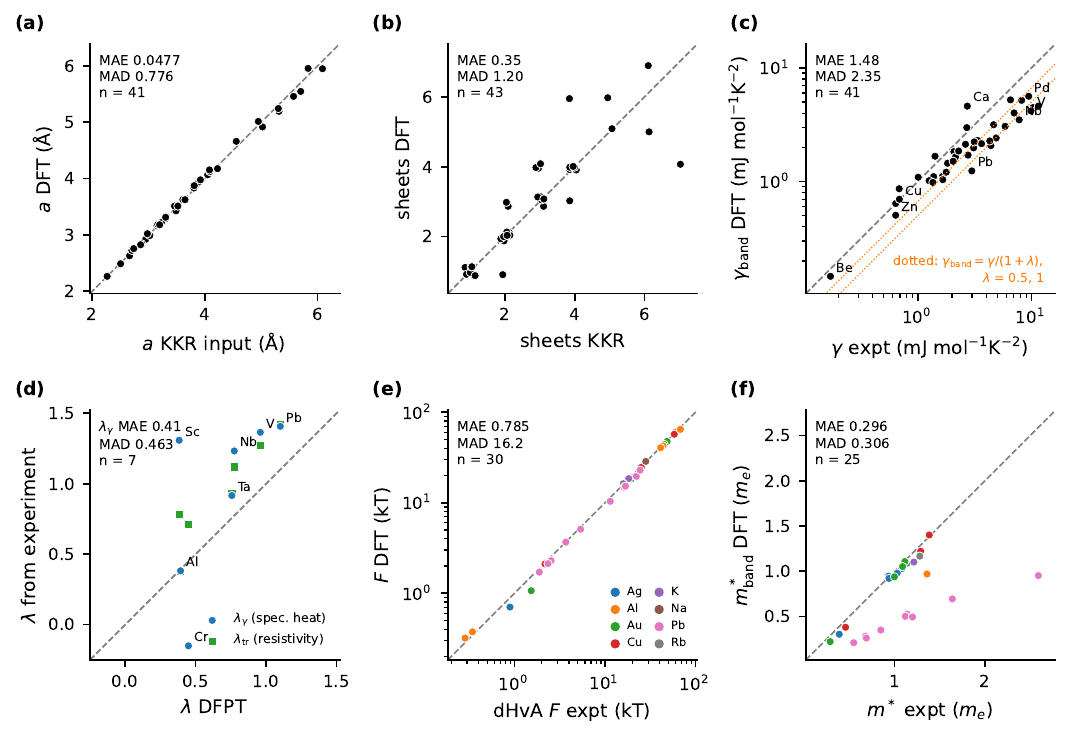}
\caption{Benchmark for elemental metals. (a) Lattice constant, KKR input
vs.\ relaxed DFT. (b) Number of Fermi sheets. (c) Experimental Sommerfeld
coefficient vs.\ the bare band value; dotted lines mark
$\gamma_{\rm band}=\gamma/(1+\lambda)$. (d) Electron-phonon coupling from
the measured specific heat and resistivity combined with the FermisurfDB
$N(\EF)$ and $\omega_p$, vs.\ the DFPT value of the JARVIS
superconductor dataset~\cite{choudhary2022}. (e) dHvA frequencies and (f)
cyclotron masses, experiment vs.\ DFT, for all measured orbits (Table~S4
lists the main orbit of each metal). MAE and MAD are in the units of the
axes; MAD: mean absolute deviation of the reference (KKR or experimental)
values from their mean.}
\label{fig:benchmark}
\end{figure}

We benchmarked FermisurfDB first on 43 elemental metal structures (41
elements) against the KKR
surfaces of HZDR~\cite{hzdr} and experiment (Figure~\ref{fig:benchmark};
Table~S4). The relaxed lattice constants agree with the KKR inputs to
0.048~\AA, and the number of Fermi sheets to 0.35 per metal
[Figure~\ref{fig:benchmark}(a,b)]. The
Fermi-surface quantities are bare band values, whereas measured quantities
also contain the dressing of the electrons by phonons, described by the
electron-phonon coupling constant $\lambda$~\cite{grimvall1981}. The
Fermi surface alone therefore does not give $\lambda$, but comparing it
with experiment does. The bare Sommerfeld coefficients lie below the
measured values~\cite{stewart1983} for most metals
[Figure~\ref{fig:benchmark}(c)], as expected from
$\gamma_{\mathrm{exp}}=(1+\lambda)\gamma_{\mathrm{band}}$, and the ratio
gives an empirical $\lambda_\gamma$; for Pd and Pt it also contains
spin-fluctuation enhancement. For Ca, Cd, Ba, Cr, and W the band value
exceeds experiment (Table~S4), which points to errors in the
calculated $N(\EF)$ where $\EF$ falls on a steep part of the density of
states. A second, independent
estimate $\lambda_{\mathrm{tr}}$ follows from the measured room-temperature
resistivity, which in the Bloch-Gr\"uneisen picture is proportional to
$\lambda/\omega_p^2$~\cite{allen1975,grimvall1981}, with $\omega_p$
taken from the Fermi surface. These estimates give $\lambda\approx0$ for the
noble metals, 0.1-0.4 for the simple metals, and 0.9-1.4 for V, Nb, and Ta,
as expected. For the seven metals with a $\lambda$ calculated directly
from the phonons by DFPT~\cite{baroni2001} in the JARVIS superconductor
dataset~\cite{choudhary2022}, the agreement is only qualitative (mean
absolute difference 0.41, comparable to the spread of the values)
[Figure~\ref{fig:benchmark}(d)]; the deviations of Sc
(spin fluctuations) and Cr (spin-density wave~\cite{fawcett1988}) mark
physics that a nonmagnetic band calculation omits. The 30 measured dHvA
orbits of Na, K, Rb, Cu, Ag, Au, Al, and
Pb~\cite{shoenberg1964,shoenberg1962,halse1969,anderson1970,anderson1965}
span more than two orders of magnitude [Figure~\ref{fig:benchmark}(e)].
Their median relative error is 5.0\%, and 3.0\% for orbits above 5~kT. The
large belly (equatorial) and four-lobed rosette orbits of the alkali and
noble metals agree to 1-5\%; the hardest cases are the small orbits around
the necks that join the Ag and Au sheets to the neighbouring zones (21\% and
30\% too small), whose
size depends on the position of the $d$ bands and, for Au, on spin-orbit
coupling. The band masses are smaller than the measured cyclotron masses by
roughly $1+\lambda$ [Figure~\ref{fig:benchmark}(f)], from about 1.0 for the
noble-metal bellies to 2.2-2.7 for strongly coupled Pb ($\lambda_\gamma=1.4$,
Table~S4), a third view of the same enhancement. Agreement between these routes thus tests the
Fermi-surface quantities $N(\EF)$, $\omega_p$, and the band masses
together.

Because compounds make up 98\% of FermisurfDB, we also compared it with
quantum-oscillation data for seven compounds (Table~\ref{tab:compounds}),
using the production entries without any adjustment of $\EF$.
Experimental and calculated orbits of the same field direction are matched
one to one, closest pairs first, and only within a factor of two in
frequency; 13 of the 16 measured orbits have a counterpart. The large
orbits agree well: the $\pi$ orbit of MgB$_2$, the X-point ellipsoid of
LaB$_6$, the cylinder of PdCoO$_2$, and three of four PdTe$_2$ orbits are
within 1-7\%. The PdCoO$_2$ band masses (2.0 and 2.4), however, exceed the
measured cyclotron masses (1.45 and 1.53); the band velocities and $N(\EF)$
give the same mass, so the calculated band is flatter than the real one. The
PdTe$_2$ $\lambda$ orbit shows a smaller excess (0.95 against 0.74). The MgB$_2$ $\sigma$ cylinders are 10-19\% too large, as in
earlier band calculations, and our MgB$_2$ band masses (0.26, 0.32, 0.32)
match the calculated values reported in ref~\citenum{yelland2002} (0.25,
0.31, 0.32), an independent check of the mass calculation. The failures
are systematic: the largest PtTe$_2$ orbit is 42\% too small, as expected
without spin-orbit coupling for Pt; the small pockets of the compensated
semimetal LaSb depend on the band overlap; and in the multifold semimetal
CoSi, spin-orbit splitting and a coarse DFT mesh (an interpolated grid of
only 17 points per direction) leave the measured pockets of 566 and 668~T
without a counterpart, and the PtTe$_2$ $\chi$ orbit has none either. Over the 43
matched orbits the median relative error is 5.2\% (5.0\% for the elements
and 6.6\% for the compounds) [Figure~\ref{fig:robustness}(a,b)]. FermisurfDB thus reproduces Fermi-surface
geometry to the accuracy of the underlying DFT band structure, with
predictable failures for small pockets, heavy elements, and coarse meshes.

\begin{table}
\caption{dHvA Frequencies of Compounds, Experiment vs.\ FermisurfDB$^a$}
\label{tab:compounds}
\footnotesize
\begin{tabular}{llllrrrrr}
\toprule
compound & JARVIS ID & field & orbit & $F_{\rm exp}$ (T) & $F_{\rm DFT}$ (T) &
error (\%) & $m^*_{\rm exp}$ & $m^*_{\rm DFT}$ \\
\midrule
MgB$_2$~\cite{carrington2003} & JVASP-1151 & [001] & $\sigma$ (min) & 551 & 658 & $+19$ & 0.55 & 0.26 \\
 & & [001] & $\sigma$ (max) & 1534 & 1688 & $+10$ & 0.61 & 0.32 \\
 & & [100] & $\pi$ & 2705 & 2728 & $+1$ & 0.44 & 0.32 \\
LaB$_6$~\cite{teklu2000} & JVASP-15014 & [100] & $\alpha_3$ & 7894 & 7840 & $-1$ & 0.66 & 0.53 \\
PdCoO$_2$~\cite{hicks2012} & JVASP-17459 & [001] & Z ($k_z=\pi$) & 29300 & 29008 & $-1$ & 1.45 & 2.41 \\
 & & [001] & $\Gamma$ ($k_z=0$) & 30700 & 28668 & $-7$ & 1.53 & 2.02 \\
PdTe$_2$~\cite{zheng2018} & JVASP-19830 & [001] & $\varphi$ & 2350 & 2472 & $+5$ & 0.56 & 0.41 \\
 & & [001] & $\kappa$ & 2675 & 2761 & $+3$ & 0.69 & 0.60 \\
 & & [001] & $\lambda$ & 3534 & 2965 & $-16$ & 0.74 & 0.95 \\
 & & [001] & $\nu$ & 5324 & 5304 & $0$ & 1.16 & 0.94 \\
PtTe$_2$~\cite{zheng2018} & JVASP-14695 & [001] & $\delta$ & 1703 & 1546 & $-9$ & 1.6 & 0.99 \\
 & & [001] & $\chi$ & 1971 & - & - & 1.6 & - \\
 & & [001] & $\varphi$ & 6068 & 3524 & $-42$ & 3.6 & 1.00 \\
LaSb~\cite{han2017} & JVASP-20064 & [100] & $\alpha$ & 212 & 265 & $+25$ & - & 0.15 \\
CoSi~\cite{huber2024} & JVASP-14893 & [111] & $\alpha$ & 566 & - & - & 0.93 & - \\
 & & [111] & $\beta$ & 668 & - & - & 0.99 & - \\
\bottomrule
\end{tabular}

$^a$Field directions refer to the conventional cell; $F$ in tesla (T);
error $=(F_{\rm DFT}-F_{\rm exp})/F_{\rm exp}$; $m^*$ in
units of $m_e$ (experiment, cyclotron mass; DFT, band mass). Orbits are
matched one to one within a factor of two in frequency; - marks measured
orbits without a calculated counterpart (and the unreported LaSb mass). Median error of
the 13 matched orbits: 6.6\%. The PdCoO$_2$
field is $6^\circ$ from $c$ in experiment and along $c$ in the calculation.
\end{table}

\begin{figure}
\centering
\includegraphics[width=\linewidth]{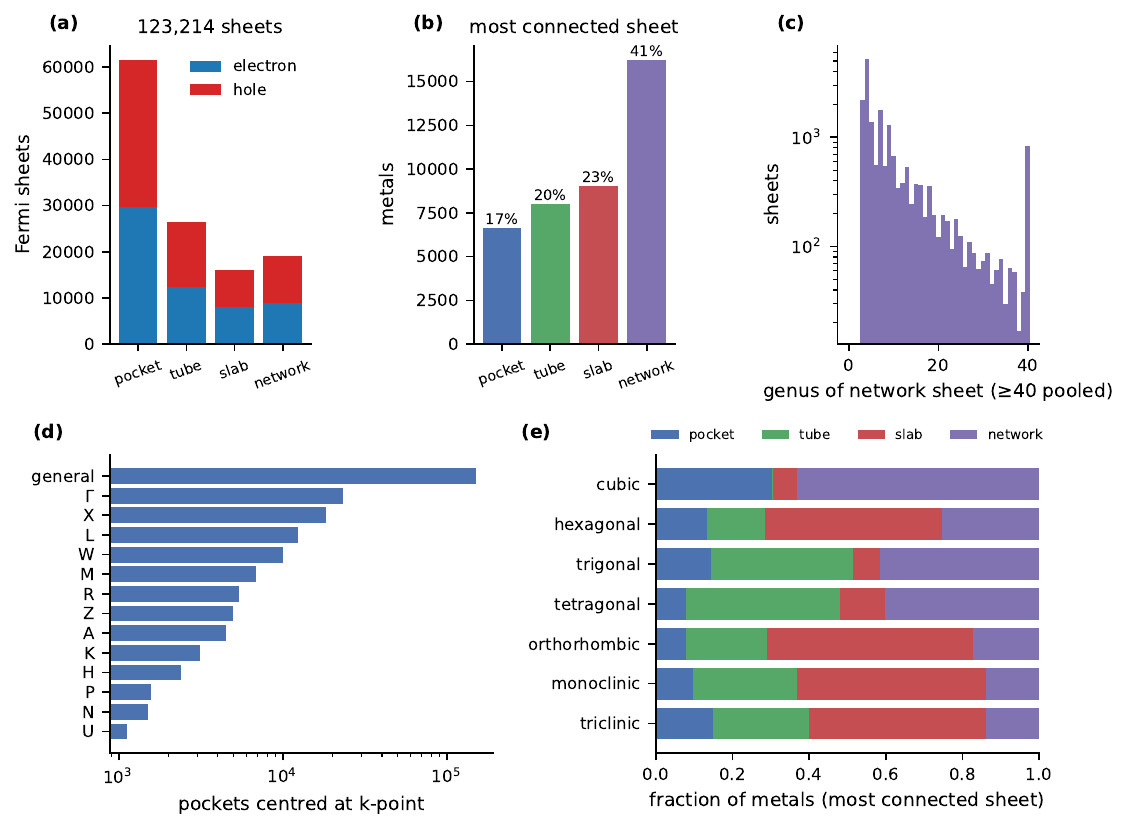}
\caption{Fermi-surface topology across FermisurfDB. (a) Sheet classes, split
into electron and hole sheets. (b) Metals classified by their most
connected sheet. (c) Genus of network sheets. (d) Pocket centers. (e) Most
connected sheet by crystal system.}
\label{fig:topology}
\end{figure}

Across the database, closed pockets are the most common sheets (61,545 of
123,214), followed by tubes, networks, and slabs
[Figure~\ref{fig:topology}(a)]. Most metals nevertheless have at least one
open sheet: the most connected sheet is a network in 41\% of the metals, a
slab in 23\%, a tube in 20\%, and only 17\% have pockets alone
[Figure~\ref{fig:topology}(b)]. Network sheets are highly connected, with a
median genus of 7 [Figure~\ref{fig:topology}(c)]. Topology follows crystal symmetry
[Figure~\ref{fig:topology}(e)]. In cubic metals the most connected sheet is
a network in 63\% of cases and a pocket in 30\%, while tubes are almost
absent, because a sheet open along one cube axis is, by symmetry, also open
along the other two, and the symmetry-equivalent tubes usually join into a
network. In hexagonal metals 46\% have a slab, in tetragonal metals tubes
and networks dominate (40\% each), and about half of the orthorhombic,
monoclinic, and triclinic metals have a slab. A $\chi^2$ test rejects
independence of topology and crystal system (18 degrees of freedom); because
any dependence is significant at this sample size, we quote the effect size,
a Cram\'er's $V$ of 0.38.
The trend is not an artifact of hypothetical compounds: for the 9,376
experimentally known metals $V=0.35$ and 60\% of the cubic ones have a
network [Figure~\ref{fig:robustness}(e)]. Low-symmetry and layered structures thus
favor quasi-two-dimensional Fermi surfaces, which support open orbits and
non-saturating magnetoresistance~\cite{ashcroft1976}, angle-dependent
magnetoresistance oscillations~\cite{yamaji1989}, and
nesting~\cite{johannes2008}. FermisurfDB contains 6,326 metals whose sheets are
all tubes or slabs, 1,078 of them experimentally known, as candidates for
anisotropic transport and density-wave studies. Pocket centers (counted
per connected pocket, so a sheet can contribute several), after
general $k$-points, are most often $\Gamma$, followed by X, L, W, and M
[Figure~\ref{fig:topology}(d)].

\begin{figure}
\centering
\includegraphics[width=\linewidth]{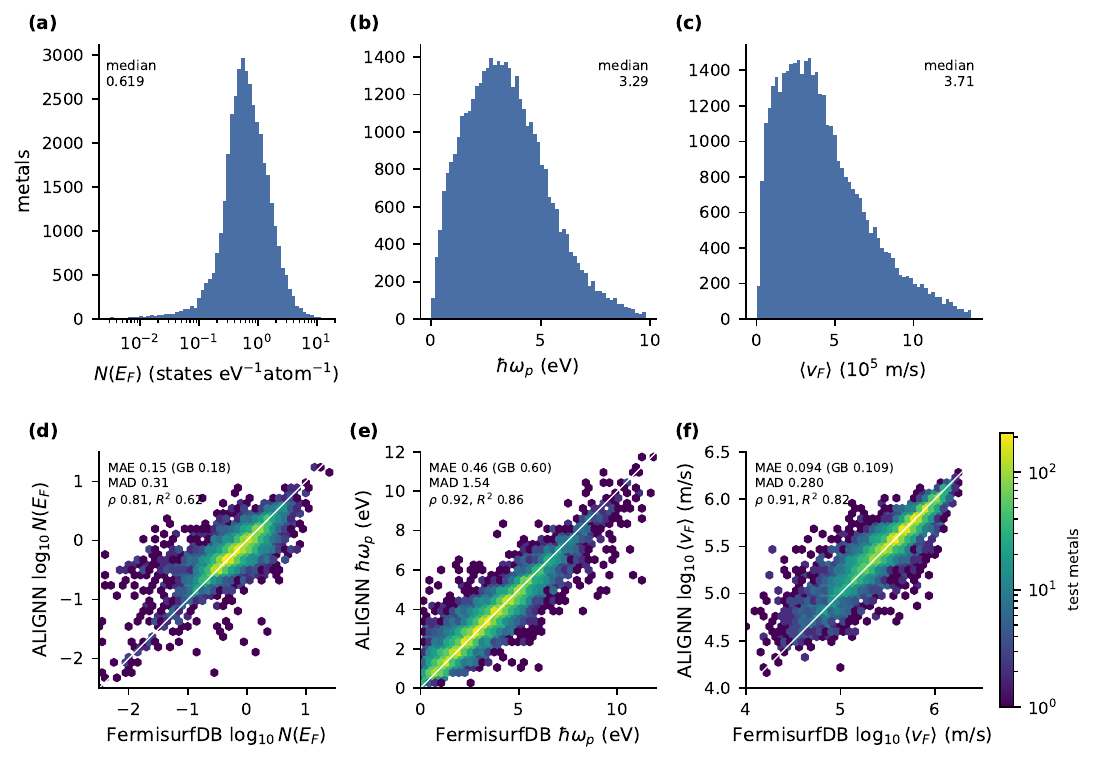}
\caption{Electronic descriptors and their prediction from the crystal
structure. Distributions over FermisurfDB of (a) $N(\EF)$, (b) plasma
energy, and (c) DOS-weighted mean Fermi velocity. (d-f) ALIGNN predictions
of the same quantities vs.\ FermisurfDB for the 7,994 test metals, with the
mean absolute error (MAE; gradient-boosting value in parentheses), the
mean absolute deviation of the test values (MAD), the Spearman correlation
$\rho$, and $R^2$.}
\label{fig:descml}
\end{figure}

The descriptors at $\EF$ [Figure~\ref{fig:descml}(a-c)] have medians of 0.62
states\,eV$^{-1}$atom$^{-1}$ for $N(\EF)$, 3.3~eV for $\hbar\omega_p$, and
$3.7\times10^5$~m\,s$^{-1}$ for $v_F$; for bcc Na, FermisurfDB gives 0.47
states\,eV$^{-1}$atom$^{-1}$, 6.0~eV, and $1.0\times10^6$~m\,s$^{-1}$,
close to the free-electron values. $N(\EF)$ and $v_F$ are anticorrelated
(Spearman $-0.56$), whereas $\omega_p$ is nearly independent of $N(\EF)$
(Spearman $-0.12$), because it depends on the product rather than the ratio of
sheet area and velocity (Figure~\ref{fig:descriptors}).

The topology labels can also be compared with superconductivity data. For
555 metals in the JARVIS density functional perturbation theory (DFPT)~\cite{baroni2001}
superconductor dataset~\cite{choudhary2022}, which was preselected with
BCS-inspired criteria, $\lambda$ and $T_c$ increase only weakly with
$N(\EF)$ (Spearman 0.35 and 0.34), because the electron-phonon matrix
elements and phonon frequencies vary at least as much as $N(\EF)$. Metals
whose most connected sheet is a pocket have a median $\lambda$ of 0.28
(bootstrap 95\% confidence interval 0.24-0.31), whereas metals with tubes,
slabs, and networks have 0.34, 0.40, and 0.40 (Kruskal-Wallis
$p=5\times10^{-9}$; Hodges-Lehmann shift of 0.11 between pocket-only and
open metals, 95\% interval 0.08-0.14), and median $T_c$ values of 0.1~K
against 0.9-1.7~K (Figure~\ref{fig:usecases}). Pocket-only metals, however,
also have a lower $N(\EF)$, and the difference is confined to the lower
half of the $N(\EF)$ distribution. A regression of $\lambda$ on the
topology class with $N(\EF)$, atoms per cell, light-element content, and
crystal system as covariates leaves a smaller open-sheet effect of 0.08
(bootstrap 95\% interval 0.00-0.16). Open sheets therefore go with stronger
coupling largely through a higher density of states, with at most a modest
contribution of the topology itself. The highest calculated $T_c$ values belong to metals
with slab-like (MgB$_2$, CaB$_2$, VC, LiC, LaN$_2$) or network (MoN, ZrN,
KB$_6$) Fermi surfaces. In MgB$_2$ the open sheets include the $\sigma$-band
cylinders whose coupling to the boron bond-stretching modes drives the
superconductivity~\cite{nagamatsu2001,kortus2001,choi2002}.

With nearly 40,000 entries computed in one consistent workflow, FermisurfDB
is also a training set for machine learning, which could estimate
Fermi-surface properties of structures for which no DFT calculation exists.
We trained two kinds of models on the same random 80/20 split (31,972
training and 7,994 test metals): gradient-boosting
models~\cite{pedregosa2011} on composition-averaged element descriptors and
simple structural features, and the ALIGNN graph neural
network~\cite{choudhary2021alignn}, which learns directly from the atomic
structure. ALIGNN gives the lower test errors for all three
descriptors: mean absolute errors of 0.15 against 0.18 for
$\log_{10}N(\EF)$ (0.31 for a constant prediction), 0.46 against 0.60~eV for
$\hbar\omega_p$, and 0.094 against 0.11 for $\log_{10}v_F$, with Spearman
correlations of 0.81, 0.92, and 0.91 [Figure~\ref{fig:descml}(d-f)]. The
ALIGNN errors are 2.0, 3.3, and 3.0 times smaller than the mean absolute
deviation (MAD) of the test values, against 1.7, 2.6, and 2.6 for gradient
boosting. The density of states is the hardest
of the three ($R^2=0.62$, compared with 0.86 and 0.82), because it depends
on the band dispersion in a narrow window around $\EF$, whereas
$\omega_p$ and $v_F$ are averages over the whole Fermi surface. Because the
split is random, polymorphs of a composition can appear in both sets; with
all entries of a reduced formula kept on the same side, the
ALIGNN errors rise only slightly, to 0.17, 0.52~eV, and 0.10 (gradient
boosting: 0.19, 0.63~eV, and 0.11).
These results are a first benchmark for structure-to-Fermi-surface models; hybrid
language-model and graph-network models~\cite{li2025hybrid} may improve
them further (Supporting Information).

Band energies are taken from the \texttt{vasprun.xml} file of the
JARVIS-DFT~\cite{choudhary2020,choudhary2018optics,choudhary2025jarvis} linear-optics calculation of each metal or,
when none is available, of its self-consistent run (33,465 and 6,501
metals). JARVIS-DFT uses VASP~\cite{kresse1996,kresse1996cms} with PAW
potentials~\cite{blochl1994,kresse1999}, the OptB88vdW
functional~\cite{klimes2010,klimes2011}, and automatically converged
$k$-point meshes~\cite{choudhary2019kpoints}; spin-orbit coupling is not
included. A material is included if its band gap is zero and at least one
band crosses $\EF$. Bands within 1.5~eV of $\EF$ are fitted with
BoltzTraP2 star functions~\cite{madsen2018,pickett1988} (five times as many as there are irreducible $k$-points) and evaluated by FFT on a $\Gamma$-centered
grid. Isosurfaces are extracted with scikit-image~\cite{vanderwalt2014};
$N(\EF)=gV_c(2\pi)^{-3}\sum_n\int_{S_n}dS/\hbar|\mathbf{v}_n|$ and the
plasma-frequency tensor are surface integrals over the sheets $S_n$, with
spin degeneracy $g$. A sheet is electron-like if its empty region
percolates and its occupied region does not, hole-like in the reverse case,
and otherwise classified by the sign of $dA/dE$. dHvA orbits are found by
slicing a periodic spline of each band with 48 planes per period, and band
masses from $m^*=(\hbar^2/2\pi)\partial A_{\mathrm{ext}}/\partial E$.
Topology is obtained from the wrap rank of the connected occupied and empty
regions on the periodic grid, and high-symmetry points from
jarvis-tools~\cite{choudhary2020} after matching the standardized and
calculation cells. The workflow, \texttt{fermisurf}, depends only on
BoltzTraP2, NumPy~\cite{harris2020}, SciPy~\cite{virtanen2020},
scikit-image, spglib~\cite{togo2024}, ASE~\cite{larsen2017}, and
matplotlib~\cite{hunter2007}. Full
details, the convergence and validation tests, and the data format are
given in the Supporting Information.

{\sloppy
The FermisurfDB data (\texttt{metrics.json}, sheet images, and interactive views
for every metal) can be explored at \fsurl{} on
AtomGPT.org~\cite{lee2026agapi,choudhary2026tools} and will be deposited with
JARVIS under a persistent identifier. The database is still expanding as new
JARVIS-DFT calculations are added. The \texttt{fermisurf} code and the
scripts used to build the database, benchmark, validation, and figures are
available at \url{https://github.com/atomgptlab/fermisurf}. The
experimental benchmark sets (dHvA frequencies, specific heat, and
electron-phonon coupling) and the machine-learning train/test splits will be
available as tasks on
JARVIS-Leaderboard~\cite{choudhary2024leaderboard}.\par}

FermisurfDB inherits the approximations of semilocal DFT: band positions
accurate to a few tenths of an eV, no spin-orbit coupling, and no strong
correlations. Small pockets,
heavy-element compounds, and correlated $3d$, $4f$, and $5f$ materials
should therefore be used with care; the ICSD and
formation-energy flags of every entry allow such filtering, and 754 entries
with a nonzero TB-mBJ band gap in JARVIS-DFT, of 10,609 with such a
calculation, may be insulators in reality. In summary,
FermisurfDB provides per-band Fermi surfaces and descriptors for \nmetals{}
metals, validated numerically and benchmarked against dHvA, specific-heat,
and transport data for elements and compounds. It shows that Fermi-surface
topology follows crystal symmetry and that open Fermi sheets go with
stronger electron-phonon coupling, mostly through a higher density of
states, and it provides a reference set for
interpreting experiments, screening metals by their Fermi-surface geometry,
and training machine-learning models of metallic electronic structure. In
future work we will use the universal SlaKoNet tight-binding model, which
covers the periodic table~\cite{choudhary2025slakonet} and already powers the
web application, to extend the database itself to structures beyond
JARVIS-DFT, after validating its Fermi surfaces against DFT.

\begin{acknowledgement}
We thank the developers of the HZDR Fermi Surface Explorer for making their
KKR Fermi surfaces publicly available.
This work was supported by the National Science Foundation under Award
No.~2607469 and the U.S. Department of Energy under Award No.~DE-SC0026725.
During the preparation of this work, the authors used large language models
(LLMs) to assist with drafting and editing portions of this manuscript. After
using these tools, the authors reviewed and edited the content as needed and
take full responsibility for the content of the published article.
\end{acknowledgement}

\begin{suppinfo}
Methods; validation, robustness, and convergence tests (Figure S1, Tables
S1-S3); benchmark of 43 elemental metal structures (Table S4); electronic
descriptors and applications to superconductivity, quasi-two-dimensional
and heavy-electron metals, and machine learning (Figures S2 and S3); data
record (Table S5)
(PDF).
\end{suppinfo}

\nocite{%
choudhary2020,choudhary2018optics,choudhary2025jarvis,kresse1996,%
kresse1996cms,blochl1994,kresse1999,klimes2010,klimes2011,%
choudhary2018elastic,monkhorst1976,choudhary2019kpoints,madsen2018,%
pickett1988,lorensen1987,lewiner2003,vanderwalt2014,virtanen2020,%
ambrosch2006,gajdos2006,onsager1952,rourke2012,setyawan2010,togo2024,%
harris2020,larsen2017,hunter2007,plotly,ganose2021,ong2013,ebert2011,%
hzdr,stewart1983,grimvall1981,baroni2001,choudhary2022,fawcett1988,%
allen1975,crc84,mcmillan1968,nagamatsu2001,kortus2001,choi2002,%
gruner1988,johannes2008,mackenzie2003,imada1998,pedregosa2011,%
choudhary2021alignn,li2025hybrid}
\bibliography{references}

\clearpage
\section*{TOC Graphic}
\begin{center}
\fbox{\includegraphics[width=3.25in,height=1.75in,keepaspectratio]{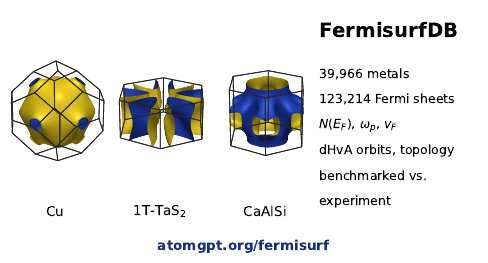}}
\end{center}

\clearpage
\setcounter{section}{0}
\setcounter{figure}{0}
\setcounter{table}{0}
\setcounter{equation}{0}
\setcounter{secnumdepth}{2}
\renewcommand{\thesection}{S\arabic{section}}
\renewcommand{\thefigure}{S\arabic{figure}}
\renewcommand{\thetable}{S\arabic{table}}
\renewcommand{\theequation}{S\arabic{equation}}
\sloppy

\begin{center}
{\LARGE\bfseries\sffamily Supporting Information for:\\[0.3em]
Fermisurf: A Large-Scale First-Principles Database, Open-Source Tools,
and Machine-Learning Models for Fermi Surfaces\par}
\bigskip
{\large\sffamily Seojun Kwon and Kamal Choudhary\par}
\end{center}
\bigskip

This Supporting Information gives the computational details, the
validation and convergence tests, the full benchmark of the elemental
metals, the database-wide analyses, and the data format. Figures 1-5 and
Table 1 refer to the main text.

\section{Methods}
\label{sec:methods}

\textit{Data and selection.} Band energies are taken from the
\texttt{vasprun.xml} files of
JARVIS-DFT~\cite{choudhary2020,choudhary2018optics,choudhary2025jarvis}, which
uses VASP~\cite{kresse1996,kresse1996cms} with PAW
potentials~\cite{blochl1994,kresse1999}, the OptB88vdW
functional~\cite{klimes2010,klimes2011,choudhary2018elastic}, and
automatically converged Monkhorst-Pack
meshes~\cite{monkhorst1976,choudhary2019kpoints}, without spin-orbit
coupling. We use the linear-optics run~\cite{choudhary2018optics}
(33,465 metals) or, when none exists, the self-consistent run (6,501
metals). Calculations whose two spin channels differ are treated with both
channels and spin degeneracy $g=1$, all others with one channel and $g=2$.
A material is included if its JARVIS-DFT band gap is zero and at least one
band crosses $\EF$; 351 materials with a zero gap but no crossing band and
about 1,800 incomplete files are excluded. The set contains 623 elemental
metals (including polymorphs), 11,273 binary, 25,387 ternary, 2,458
quaternary, and 225 higher-order compounds; 9,376 are linked to ICSD
entries.

\textit{Interpolation and surfaces.} Bands within 1.5~eV of $\EF$ are fitted
with BoltzTraP2~\cite{madsen2018} in star functions~\cite{pickett1988},
\begin{equation}
\varepsilon_n(\kF) = \sum_{\Lambda} c_{n\Lambda} S_\Lambda(\kF),
\qquad
S_\Lambda(\kF) = \frac{1}{n_\Lambda}\sum_{\mathbf{R}\in\Lambda}
e^{i\kF\cdot\mathbf{R}},
\end{equation}
with $f=5$ times as many star functions as irreducible $k$-points ($f=10$
if the fit fails). The fit passes through the DFT eigenvalues and is
evaluated by FFT on a $\Gamma$-centered grid, which also gives
$\mathbf{v}_n=\hbar^{-1}\nabla_\kF\varepsilon_n$ analytically. Sheets
$\varepsilon_n(\kF)=\EF$ are extracted by marching
cubes~\cite{lorensen1987,lewiner2003,vanderwalt2014} in one periodic cell for
the integrals. For images, the band grid is tiled over the first Brillouin
zone (the Voronoi cell of the reciprocal lattice~\cite{virtanen2020}) and
every triangle is clipped against the zone faces with a vectorized
Sutherland-Hodgman algorithm, so sheets end exactly at the zone boundary.

\textit{Descriptors.} The density of states and the plasma-frequency tensor
are surface integrals over the sheets $S_n$,
\begin{equation}
N_n(\EF) = \frac{g\,V_c}{(2\pi)^3}\int_{S_n}\frac{dS}{\hbar|\mathbf{v}_n|},
\label{eq:dos}
\end{equation}
\begin{equation}
\omega_{p,ij}^2 = \frac{e^2 g}{\varepsilon_0 (2\pi)^3}\sum_n
\int_{S_n}\frac{v_{n,i}v_{n,j}}{\hbar|\mathbf{v}_n|}\,dS,
\label{eq:wp}
\end{equation}
the Fermi-surface form of the Drude weight~\cite{ambrosch2006,gajdos2006};
we report $\hbar\omega_p=\hbar[\mathrm{Tr}(\omega_p^2)/3]^{1/2}$ and
$\gamma_{\mathrm{band}}=(\pi^2k_B^2/3)N(\EF)$ (2.357
mJ\,mol$^{-1}$K$^{-2}$ per state eV$^{-1}$atom$^{-1}$, per mole of atoms).
The Fermi velocity of a sheet is its area-weighted mean $|\mathbf{v}_n|$,
and $v_F$ of a metal is the average over sheets weighted by $N_n(\EF)$.

\textit{dHvA orbits.} For three field directions ([100], [110], [111] for
cubic, [001], [100], [120] for hexagonal, and [001], [100], [110] for other
lattices), each band, represented by a periodic cubic spline, is sliced
with 48 planes per reciprocal period. Closed contours at $\EF$ are traced
in each plane and linked into chains across planes; extrema of the area are
refined by parabolic interpolation, and orbits within 1\% in frequency are
merged. $F=\hbar A_{\mathrm{ext}}/2\pi e$~\cite{onsager1952} and
$m^*_{\mathrm{band}}=(\hbar^2/2\pi)\,\partial A_{\mathrm{ext}}/\partial E$
(central differences at $\EF\pm10$~meV), similar in spirit to
SKEAF~\cite{rourke2012}.

\textit{Carrier type and topology.} Connected components of the occupied
and empty regions of each band are found on the periodic grid. The wrap
rank $r$ of a component, the number of lattice directions along which it
connects to its own image, is obtained by tiling it $2\times2\times2$ and
counting components $c$, $r=\log_2(8/c)$; the genus of its boundary follows
from the Euler characteristic of the voxel region. A sheet is electron-like
if its empty region percolates and its occupied region does not, hole-like
in the reverse case, and otherwise classified by the sign of $dA_n/dE$; the
rule used is stored. A band is a \emph{pocket} if its occupied or empty
region consists only of closed components, and otherwise a \emph{tube},
\emph{slab}, or \emph{network} according to the smaller of the largest wrap
ranks of the two regions; a metal is labelled by its most connected sheet.
Pocket centers are matched to high-symmetry points in the
Setyawan-Curtarolo convention~\cite{setyawan2010}, taken from
jarvis-tools~\cite{choudhary2020} for the spglib~\cite{togo2024}
standardized cell and mapped into the calculation frame by matching the
metric tensors of the two cells.

\textit{Implementation.} The \texttt{fermisurf} package reads
\texttt{vasprun.xml} with a streaming parser and uses BoltzTraP2,
NumPy~\cite{harris2020}, SciPy~\cite{virtanen2020},
scikit-image~\cite{vanderwalt2014}, spglib, ASE~\cite{larsen2017},
matplotlib~\cite{hunter2007}, and plotly~\cite{plotly}. It does not depend
on IFermi~\cite{ganose2021} or pymatgen~\cite{ong2013}. Every entry records
the code version that produced it.

\section{Validation and convergence}
\label{sec:validation}

\textit{Independent implementation.} On 69 metals with 201 sheets
(benchmark elements and 28 compounds with up to 12 atoms per cell),
\texttt{fermisurf} agrees with an earlier implementation based on IFermi
0.3.8 and pymatgen to a median relative difference of $3\times10^{-7}$ in
sheet area and about $10^{-4}$ in $N(\EF)$, $\omega_p$, and $v_F$, with
identical electron counts, carrier types, and dHvA orbits
(Table~\ref{tab:validation}). The largest differences occur for two sheets
smaller than 0.04~\AA$^{-2}$; the topology differences are pocket-center
labels, which the earlier version assigned in a rotated $k$-path frame.

\begin{table}[htbp]
\caption{Agreement between \texttt{fermisurf} and the earlier IFermi-based
implementation on 69 metals and 201 Fermi sheets. Relative differences are
$|x_{\mathrm{new}}-x_{\mathrm{old}}|/|x_{\mathrm{old}}|$ per sheet.}
\label{tab:validation}
\begin{ruledtabular}
\begin{tabular}{lccc}
Quantity & Median & 95th percentile & Maximum \\
\hline
Sheet area & $3\times10^{-7}$ & $2\times10^{-6}$ & $3\times10^{-4}$ \\
$N_n(\EF)$ & $8\times10^{-5}$ & $3\times10^{-3}$ & 0.25 \\
Plasma energy & $4\times10^{-5}$ & $6\times10^{-4}$ & 0.18 \\
Mean $v_F$ & $8\times10^{-5}$ & $1\times10^{-3}$ & 0.32 \\
Electron count & 0 & 0 & 0 \\
\hline
Identical electron/hole type & \multicolumn{3}{c}{201/201} \\
Identical dHvA orbits (to 10~T) & \multicolumn{3}{c}{201/201} \\
Identical sheet topology & \multicolumn{3}{c}{176/201 (all differences are pocket-center labels)} \\
\end{tabular}
\end{ruledtabular}
\end{table}

\begin{figure}[htbp]
\centering
\includegraphics[width=\linewidth]{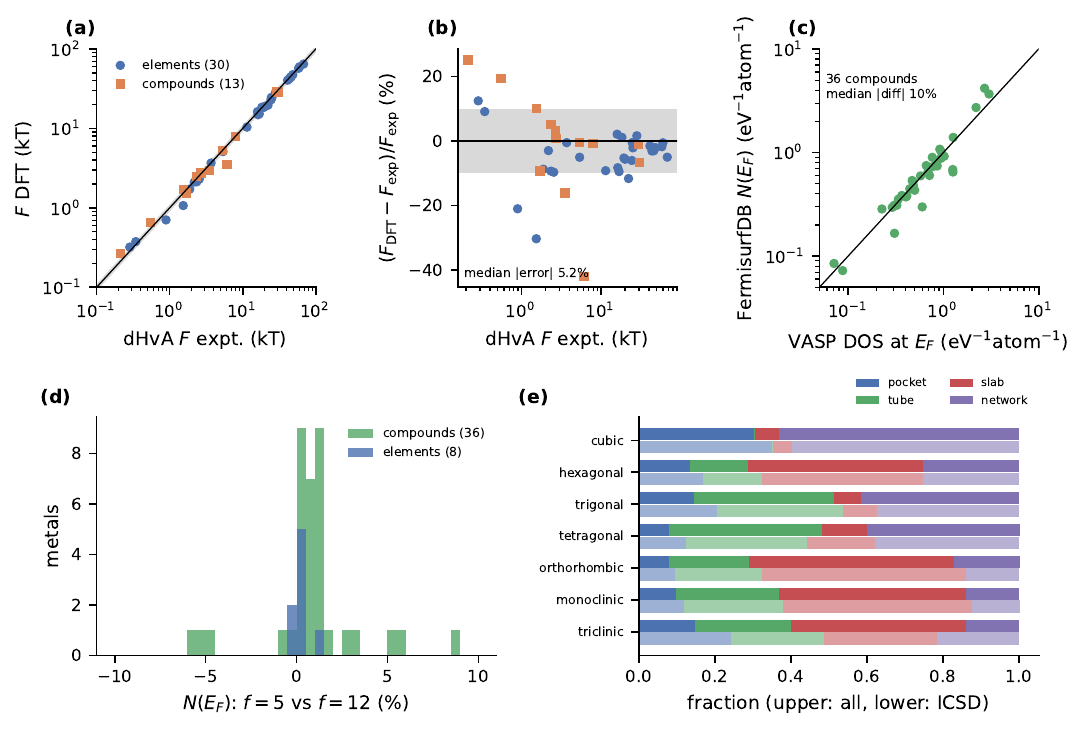}
\caption{Validation and robustness. (a) dHvA frequencies, experiment vs.\
DFT, for 30 orbits of 8 elements and the 13 matched orbits of 7 compounds; gray band,
$\pm10\%$. (b) Relative error vs.\ frequency. (c) FermisurfDB $N(\EF)$ vs.\ the
VASP density of states at $\EF$ for 36 compounds. (d) Change of $N(\EF)$
between interpolation factors 5 and 12. (e)
Most connected sheet by crystal system for all metals (upper bars) and for
experimentally known metals (lower bars).}
\label{fig:robustness}
\end{figure}

\textit{VASP density of states.} For 36 random compounds (3-20 atoms per
cell), $N(\EF)$ agrees with the broadened VASP density of states at $\EF$
from the same file with a Spearman correlation of 0.97 and a median signed
difference of 0.1\%, i.e., without systematic bias
[Figure~\ref{fig:robustness}(c)]. The median absolute difference is 10\%
(Table~\ref{tab:convergence-c}); the largest occur for sharp peaks at $\EF$,
such as in HoCo$_2$ and TmCo$_2$, which the broadened DOS averages out.

\textit{Interpolation factor.} For eight elements (Table~\ref{tab:convergence}),
$f=5$ changes $N(\EF)$ by at most 1.1\%, the sheet area by 0.6\%, and
$\omega_p$ by 0.9\% relative to $f=12$, and the dHvA frequencies by about
1~T (up to 76~T for small orbits in Mg); relaxation and optics runs agree
to better than 0.1\%. For the 36 compounds (Table~\ref{tab:convergence-c}),
whose DFT meshes are coarser, $N(\EF)$ changes by a median of 1.0\% and at
most 8.8\% [Figure~\ref{fig:robustness}(d)], and the topology class of every
sheet is unchanged. We therefore assign the integrated descriptors an
interpolation uncertainty of about 1\% for elements and 5\% for typical compounds; pockets
much smaller than the mesh spacing, as in CoSi, can be missed.

\begin{table}[htbp]
\caption{Convergence of FermisurfDB descriptors for eight benchmark metals.
$n_k$: irreducible $k$-points of the DFT calculation; grid: interpolated
mesh at factor $f=5$. $\Delta N$, $\Delta A$, $\Delta\omega_p$: relative
change of $N(\EF)$, total sheet area, and plasma energy with respect to
$f=12$ (\%). $|\Delta F|$: largest change of a dHvA frequency at $f=5$ with
respect to $f=12$ (T); $n_F$: number of distinct orbits at $f=12$. Last
column: change of $N(\EF)$ when the relaxation run is used instead of the
optics run (\%). For Nb the number of resolved orbits differs between $f=5$
and $f=12$, so the frequencies cannot be paired.}
\label{tab:convergence}
\begin{ruledtabular}
\footnotesize\setlength{\tabcolsep}{3pt}
\begin{tabular}{lrcrrrrrrrr}
 & & & \multicolumn{3}{c}{$\Delta N$ (\%)} & & & & & \\
\cline{4-6}
Metal & $n_k$ & Grid ($f=5$) & $f=3$ & $f=5$ & $f=8$ & $\Delta A$ (\%) &
$\Delta\omega_p$ (\%) & $|\Delta F|$ (T) & $n_F$ & Relax (\%) \\
\hline
Na & 455 & $67^3$ & 0.01 & 0.00 & 0.00 & $-0.02$ & $-0.01$ & 1 & 3 & 0.0 \\
Mg & 972 & $79\times79\times41$ & 2.80 & 1.07 & 0.42 & $-0.55$ & $-0.92$ & 76 & 29 & 0.0 \\
Al & 752 & $77^3$ & 0.05 & $-0.46$ & $-0.18$ & $-0.29$ & $-0.29$ & 5 & 12 & 0.0 \\
Cu & 1240 & $91^3$ & 0.13 & 0.07 & 0.03 & 0.01 & $-0.03$ & 1 & 5 & 0.0 \\
Zn & 1690 & $101\times101\times45$ & 0.79 & 0.39 & 0.15 & $-0.28$ & $-0.44$ & 1 & 7 & 0.0 \\
Nb & 897 & $83^3$ & 0.45 & 0.24 & 0.10 & $-0.02$ & $-0.14$ & - & 21 & 0.0 \\
W & 1661 & $103^3$ & $-0.15$ & 0.10 & 0.10 & $-0.22$ & $-0.16$ & 1 & 25 & 0.0 \\
Pb & 816 & $79^3$ & 0.28 & 0.15 & 0.06 & 0.00 & $-0.07$ & 1 & 13 & 0.0 \\
\end{tabular}
\end{ruledtabular}
\end{table}

\begin{table}[htbp]
\caption{Convergence and independent validation for 36 randomly chosen
compounds (3-20 atoms per cell). Statistics of the absolute relative
difference between $f=5$ and $f=12$, and between FermisurfDB and the VASP total
DOS at $\EF$ from the same calculation.}
\label{tab:convergence-c}
\begin{ruledtabular}
\begin{tabular}{lccc}
Quantity & Median & 90th percentile & Maximum \\
\hline
$N(\EF)$, $f=5$ vs.\ $f=12$ & 1.0\% & 5.3\% & 8.8\% \\
Plasma energy, $f=5$ vs.\ $f=12$ & 1.0\% & 2.8\% & 5.8\% \\
Topology class, $f=5$ vs.\ $f=12$ & \multicolumn{3}{c}{identical for 36/36 metals and all sheets} \\
$N(\EF)$, FermisurfDB vs.\ VASP DOS & 10\% & 46\% & 54\% \\
\end{tabular}
\end{ruledtabular}
\end{table}

\section{Benchmark of elemental metals}
\label{sec:bench-si}

Table~S4 compares FermisurfDB with the Korringa-Kohn-Rostoker (KKR)
calculations~\cite{ebert2011} of the Helmholtz-Zentrum Dresden-Rossendorf
(HZDR) Fermi Surface Explorer~\cite{hzdr} and with experiment. The relaxed
lattice constants agree with the KKR inputs to 0.048~\AA\ (MAD 0.78~\AA);
the soft alkali and alkaline-earth metals are 2-3\% too small. The number
of sheets agrees to 0.35 per metal, or 0.29 without $\beta$-Sn, for which
HZDR uses a cell twice as large. The remaining differences come from small
pockets that depend on band positions at the 0.1~eV level (e.g., Sr) and
from the magnetic states of Cr and Fe. Of 115 matched sheets, 90 (78\%) have
the same carrier type; about ten mismatches are nearly full bands whose
empty states form hole pockets, and the rest arise when the $dA/dE$
fallback decides (22 of 36 correct, compared with 68 of 79 for the topology
rule).

The measured Sommerfeld coefficients~\cite{stewart1983} exceed the bare
band values by $(1+\lambda)$~\cite{grimvall1981} (MAE 1.48
mJ\,mol$^{-1}$K$^{-2}$ over 41 metals). The empirical coupling
$\lambda_\gamma=\gamma_{\mathrm{exp}}/\gamma_{\mathrm{band}}-1$ is close to
zero for Cu, Ag, and Au, 0.1-0.4 for Na, K, Mg, and Al, and 0.9-1.4 for V,
Nb, and Ta. For the seven metals with a JARVIS DFPT~\cite{baroni2001}
coupling~\cite{choudhary2022}, $\lambda_\gamma$ and $\lambda_{\mathrm{DFPT}}$
agree to 0.41 (MAD 0.46), a qualitative comparison; Sc (spin fluctuations)
and Cr (spin-density wave~\cite{fawcett1988}) deviate most. Room-temperature
resistivities from $\rho = 2\pi k_B T\lambda/(\hbar\varepsilon_0\omega_p^2)$
with a Bloch-Gr\"uneisen correction~\cite{allen1975,grimvall1981,stewart1983}
agree with experiment~\cite{crc84} to 7.2~$\mu\Omega$\,cm for seven metals
(MAD 10.6~$\mu\Omega$\,cm).

\begingroup
\setlength{\tabcolsep}{1.2pt}
\setlength{\LTcapwidth}{\textwidth}
\scriptsize
\begin{longtable}{@{}lrrccrrrrrrrrrr@{}}
\caption{$a$: lattice constant (HZDR input vs.\ relaxed DFT); e/h: matched sheets with the same electron/hole character; $\gamma$: electronic specific-heat coefficient (mJ\,mol$^{-1}$K$^{-2}$)~\cite{stewart1983}; $\lambda$: electron-phonon coupling constant, expt.\ $=\gamma_\mathrm{exp}/\gamma_\mathrm{DFT}-1$, DFT from DFPT~\cite{choudhary2022}; $\rho$: resistivity at 293\,K~\cite{crc84}; $F$, $m^*$: dHvA frequency and cyclotron mass of the main orbit~\cite{halse1969,shoenberg1964,anderson1970,anderson1965}; DFT $\gamma$, $m^*$ are bare band values; MAD: MAE of a mean guess.}\label{tab:benchmark}\\
\toprule
 & \multicolumn{2}{c}{$a$ (\AA)} & Sheets & e/h & \multicolumn{2}{c}{$\gamma$} & \multicolumn{2}{c}{$\lambda$} & \multicolumn{2}{c}{$\rho$ ($\mu\Omega$\,cm)} & \multicolumn{2}{c}{$F$ (kT)} & \multicolumn{2}{c}{$m^*/m_e$} \\
\cmidrule(lr){2-3}\cmidrule(lr){6-7}\cmidrule(lr){8-9}\cmidrule(lr){10-11}\cmidrule(lr){12-13}\cmidrule(lr){14-15}
Metal & KKR & DFT & KKR/DFT & agree & Expt. & DFT & Expt. & DFT & Expt. & DFT & Expt. & DFT & Expt. & DFT \\
\midrule
\endfirsthead
\multicolumn{15}{l}{\small\itshape Table \ref{tab:benchmark} (continued)}\\
\toprule
 & \multicolumn{2}{c}{$a$ (\AA)} & Sheets & e/h & \multicolumn{2}{c}{$\gamma$} & \multicolumn{2}{c}{$\lambda$} & \multicolumn{2}{c}{$\rho$ ($\mu\Omega$\,cm)} & \multicolumn{2}{c}{$F$ (kT)} & \multicolumn{2}{c}{$m^*/m_e$} \\
\cmidrule(lr){2-3}\cmidrule(lr){6-7}\cmidrule(lr){8-9}\cmidrule(lr){10-11}\cmidrule(lr){12-13}\cmidrule(lr){14-15}
Metal & KKR & DFT & KKR/DFT & agree & Expt. & DFT & Expt. & DFT & Expt. & DFT & Expt. & DFT & Expt. & DFT \\
\midrule
\endhead
\midrule
\multicolumn{15}{r}{\small\itshape continued on next page}\\
\endfoot
\bottomrule
\endlastfoot
Li & 3.487 & 3.427 & 1/1 & 1/1 & 1.65 & 1.11 & 0.49 & - & 9.28 & - & - & - & - & - \\
Be & 2.265 & 2.265 & 2/2 & 2/2 & 0.171 & 0.15 & 0.16 & - & 3.56 & - & - & - & - & - \\
Na & 4.223 & 4.176 & 1/1 & 1/1 & 1.38 & 1.11 & 0.25 & - & 4.77 & - & 28.18 & 28.64 & - & 1.04 \\
Mg & 3.207 & 3.179 & 4/4 & 3/4 & 1.26 & 1.02 & 0.24 & - & 4.39 & - & - & - & - & - \\
Al & 4.048 & 4.067 & 2/2 & 2/2 & 1.36 & 0.98 & 0.38 & 0.39 & 2.65 & 2.77 & 41.10 & 40.47 & 1.36 & 0.97 \\
K & 5.313 & 5.193 & 1/1 & 1/1 & 2.08 & 1.83 & 0.13 & - & 7.2 & - & 18.28 & 18.49 & 1.22 & 1.10 \\
Ca & 5.572 & 5.457 & 2/2 & 1/2 & 2.73 & 4.61 & $-$0.41 & - & 3.36 & - & - & - & - & - \\
Sc & 3.307 & 3.291 & 2/2 & 0/2 & 10.34 & 4.48 & 1.31 & 0.38 & 56.2 & 27.54 & - & - & - & - \\
Ti & 2.948 & 2.921 & 4/4 & 4/4 & 3.36 & 2.30 & 0.46 & - & 39 & - & - & - & - & - \\
V & 3.022 & 2.989 & 2/2 & 2/2 & 9.9 & 4.19 & 1.37 & 0.96 & 19.7 & 14.83 & - & - & - & - \\
Cr & 2.879 & 2.840 & 2/3 & 1/2 & 1.42 & 1.67 & $-$0.15 & 0.45 & 12.5 & 7.89 & - & - & - & - \\
Fe & 2.858 & 2.825 & 4/6 & 2/4 & 4.9 & 2.42 & 1.03 & - & 9.61 & - & - & - & - & - \\
Co (hcp) & 2.503 & 2.488 & 6/7 & 5/6 & 4.4 & 2.07 & 1.12 & - & 5.6 & - & - & - & - & - \\
Co (fcc) & 3.461 & 3.512 & 4/4 & 3/4 & - & 2.88 & - & - & 5.6 & - & - & - & - & - \\
Ni & 3.519 & 3.512 & 5/5 & 5/5 & 7.04 & 4.02 & 0.75 & - & 6.93 & - & - & - & - & - \\
Cu & 3.609 & 3.626 & 1/1 & 1/1 & 0.69 & 0.69 & $-$0.01 & - & 1.678 & - & 58.14 & 57.12 & 1.39 & 1.40 \\
Zn & 2.662 & 2.629 & 3/3 & 2/3 & 0.64 & 0.51 & 0.26 & - & 5.9 & - & - & - & - & - \\
Rb & 5.699 & 5.546 & 1/1 & 1/1 & 2.63 & 2.13 & 0.24 & - & 12.8 & - & 15.92 & 16.26 & 1.28 & 1.17 \\
Sr & 6.086 & 5.949 & 2/1 & 0/1 & 3.64 & 2.16 & 0.69 & - & 13.2 & - & - & - & - & - \\
Y & 3.646 & 3.624 & 2/2 & 1/2 & 8.2 & 5.18 & 0.58 & - & 59.6 & - & - & - & - & - \\
Zr & 3.228 & 3.220 & 4/3 & 2/3 & 2.77 & 1.71 & 0.62 & - & 42.1 & - & - & - & - & - \\
Nb & 3.302 & 3.319 & 2/2 & 2/2 & 7.8 & 3.49 & 1.23 & 0.77 & 15.2 & 10.51 & - & - & - & - \\
Mo & 3.149 & 3.162 & 3/3 & 2/3 & 1.83 & 1.45 & 0.26 & - & 5.34 & - & - & - & - & - \\
Ru & 2.704 & 2.725 & 4/4 & 2/4 & 3.1 & 1.98 & 0.56 & - & 7.1 & - & - & - & - & - \\
Ag & 4.085 & 4.124 & 1/1 & 1/1 & 0.64 & 0.64 & 0.00 & - & 1.587 & - & 46.00 & 44.62 & 0.94 & 0.92 \\
Cd & 2.979 & 3.021 & 3/4 & 2/3 & 0.687 & 0.87 & $-$0.21 & - & 6.8 & - & - & - & - & - \\
La & 5.302 & 5.242 & 1/1 & 1/1 & 11.5 & 4.61 & 1.50 & - & 61.5 & - & - & - & - & - \\
Ba & 5.022 & 4.916 & 2/2 & 1/2 & 2.7 & 2.98 & $-$0.10 & - & 33.2 & - & - & - & - & - \\
Ta & 3.302 & 3.312 & 2/2 & 2/2 & 5.87 & 3.06 & 0.92 & 0.76 & 13.1 & 10.63 & - & - & - & - \\
W & 3.164 & 3.185 & 2/3 & 2/2 & 1.01 & 1.09 & $-$0.08 & - & 5.28 & - & - & - & - & - \\
Au & 4.080 & 4.153 & 1/1 & 1/1 & 0.69 & 0.70 & $-$0.01 & - & 2.214 & - & 44.93 & 43.99 & 1.11 & 1.11 \\
In & 4.556 & 4.660 & 2/2 & 2/2 & 1.66 & 1.04 & 0.60 & - & 8 & - & - & - & - & - \\
Ir & 3.837 & 3.884 & 3/4 & 3/3 & 3.14 & 2.24 & 0.40 & - & 4.7 & - & - & - & - & - \\
Pb & 4.948 & 5.013 & 2/2 & 1/2 & 2.99 & 1.24 & 1.41 & 1.10 & 20.8 & 16.10 & 22.17 & 19.59 & 1.64 & 0.69 \\
Pd & 3.889 & 3.938 & 3/3 & 3/3 & 9.46 & 5.63 & 0.68 & - & 10.54 & - & - & - & - & - \\
Pt & 3.920 & 3.977 & 3/3 & 3/3 & 6.54 & 5.23 & 0.25 & - & 10.5 & - & - & - & - & - \\
Rh & 3.805 & 3.832 & 4/4 & 4/4 & 4.65 & 3.17 & 0.47 & - & 4.3 & - & - & - & - & - \\
Tc (fcc) & 3.810 & 3.874 & 3/3 & 2/3 & - & 2.85 & - & - & - & - & - & - & - & - \\
Tc (hcp) & 2.736 & 2.757 & 6/5 & 4/5 & 4.3 & 2.28 & 0.89 & - & - & - & - & - & - & - \\
Hf & 3.196 & 3.180 & 4/4 & 4/4 & 2.15 & 1.65 & 0.30 & - & 33.1 & - & - & - & - & - \\
Os & - & 2.768 & 3/4 & 1/3 & 2.05 & 1.51 & 0.36 & - & 8.1 & - & - & - & - & - \\
Re & - & 2.787 & 5/6 & 3/5 & 2.29 & 1.86 & 0.23 & - & 17.2 & - & - & - & - & - \\
Sn & 5.831 & 5.955 & 7/4 & 4/4 & 1.78 & 1.21 & 0.47 & - & 11.5 & - & - & - & - & - \\
\midrule
MAE & \multicolumn{2}{c}{0.048} & 0.35 & & \multicolumn{2}{c}{1.48} & \multicolumn{2}{c}{0.41} & \multicolumn{2}{c}{7.16} & \multicolumn{2}{c}{0.94} & \multicolumn{2}{c}{0.23} \\
MAD & \multicolumn{2}{c}{0.776} & 1.20 & & \multicolumn{2}{c}{2.35} & \multicolumn{2}{c}{0.46} & \multicolumn{2}{c}{10.56} & \multicolumn{2}{c}{13.20} & \multicolumn{2}{c}{0.16} \\
$n$ & \multicolumn{2}{c}{41} & 43 & 90/115 & \multicolumn{2}{c}{41} & \multicolumn{2}{c}{7} & \multicolumn{2}{c}{7} & \multicolumn{2}{c}{8} & \multicolumn{2}{c}{7} \\
\end{longtable}
\endgroup

\clearpage

\section{Descriptors and applications}
\label{sec:applications}

\begin{figure}[htbp]
\centering
\includegraphics[width=\linewidth]{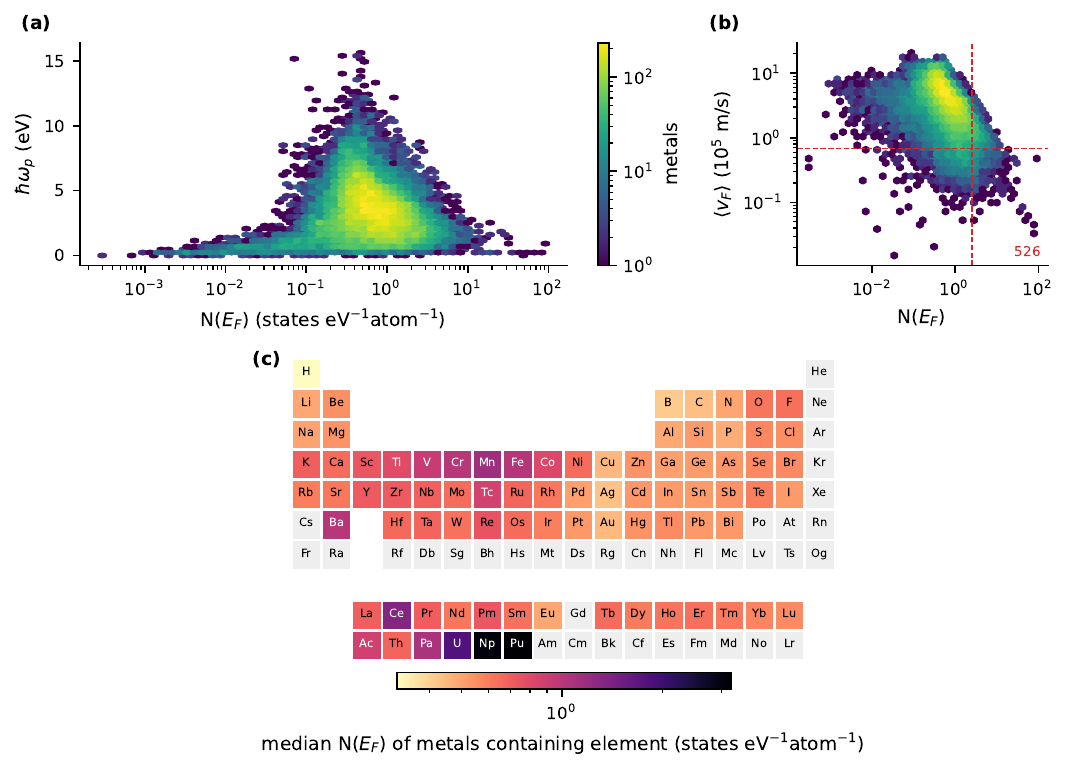}
\caption{Correlations of the electronic descriptors at $\EF$ (their
distributions are in Figure~\ref{fig:descml} of the main text). (a) Plasma energy and (b)
DOS-weighted mean Fermi velocity vs.\ $N(\EF)$; dashed lines in (b) mark the
95th percentile of $N(\EF)$ and the 5th percentile of $v_F$. (c) Median
$N(\EF)$ of the metals that contain each element (elements in at least 50
metals).}
\label{fig:descriptors}
\end{figure}

The medians over the database are 0.62 states\,eV$^{-1}$atom$^{-1}$ for
$N(\EF)$ (interquartile range 0.37-1.10), 3.3~eV for $\hbar\omega_p$
(2.1-4.7~eV), and $3.7\times10^5$~m\,s$^{-1}$ for $v_F$
[Figure~\ref{fig:descml}(a-c) of the main text]; experimentally known metals have
similar medians (0.60, 2.9~eV, $3.3\times10^5$~m\,s$^{-1}$). $\omega_p$ is
nearly independent of $N(\EF)$ (Spearman $-0.12$), because it depends on
the product rather than the ratio of sheet area and velocity, whereas
$N(\EF)$ and $v_F$ are anticorrelated ($-0.56$)
[Figure~\ref{fig:descriptors}(a,b)]. $N(\EF)$ is highest in metals
containing U, Np, Pu, Ce, Mn, or Fe, whose $f$ and $3d$ shells place narrow
bands at $\EF$ [Figure~\ref{fig:descriptors}(c)].

\begin{figure}[htbp]
\centering
\includegraphics[width=\linewidth]{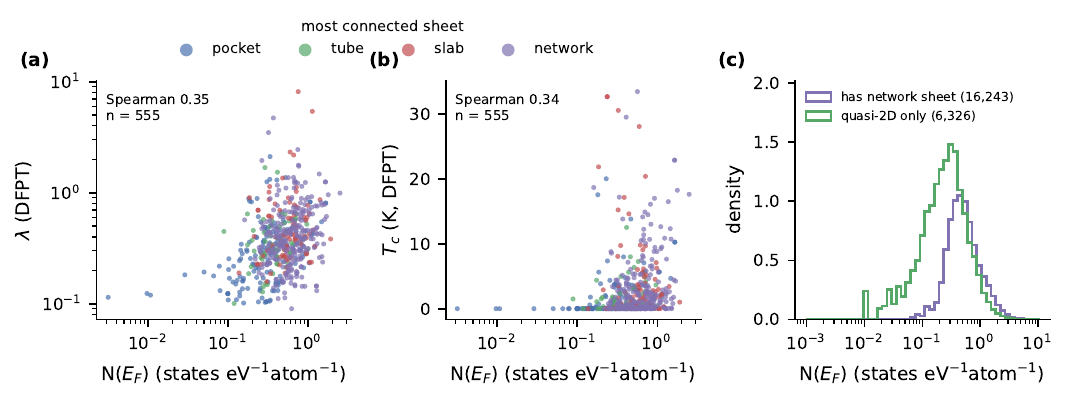}
\caption{Example applications. (a) DFPT electron-phonon coupling $\lambda$
and (b) $T_c$ from the JARVIS superconductor dataset vs.\ $N(\EF)$, colored
by the most connected sheet. (c) $N(\EF)$ of quasi-two-dimensional metals
(only tube or slab sheets) and of metals with a network sheet.}
\label{fig:usecases}
\end{figure}

\textit{Superconductivity.} In the McMillan and Allen-Dynes
theory~\cite{mcmillan1968,allen1975}, $\lambda = N(\EF)\langle
I^2\rangle/(M\langle\omega^2\rangle)$. For the 555 metals shared with the
JARVIS DFPT superconductor dataset~\cite{choudhary2022}, which was
preselected with BCS-inspired criteria, $\lambda$ and $T_c$ increase only
weakly with $N(\EF)$ (Spearman 0.35 and 0.34;
Figure~\ref{fig:usecases}(a,b)), so matrix elements and phonons vary at least
as much. Metals with only pockets (152) have a median $\lambda$ of 0.28 (95\%
bootstrap interval 0.24-0.31) and $T_c$ of 0.10~K, whereas metals with tubes
(66), slabs (90), and networks (247) have 0.34, 0.40, and 0.40 and $T_c$ of
0.9-1.7~K. A Kruskal-Wallis test over the four classes gives
$p=5\times10^{-9}$ for $\lambda$ and $1\times10^{-8}$ for $T_c$; between
pocket-only and open metals, a two-sided Mann-Whitney test gives
$p=1\times10^{-9}$, the Hodges-Lehmann shift in $\lambda$ is 0.11 (95\%
interval 0.08-0.14), and Cliff's $\delta$ is 0.33 (0.23-0.44). The effect is
confounded with $N(\EF)$: within the lowest two $N(\EF)$ quartiles the
median $\lambda$ of pocket-only and open metals is 0.21 and 0.30, and 0.30
and 0.36, whereas in the upper two quartiles it is 0.44 and 0.38, and 0.42
and 0.43. A least-squares regression of $\lambda$ on an open-sheet indicator
with $\log_{10}N(\EF)$, $\log_{10}$ of the atoms per cell, a light-element
(H, B, C, N) indicator, and crystal-system dummies gives an open-sheet
coefficient of 0.08 (bootstrap 95\% interval 0.00-0.16; 0.06 for
$\log_{10}\lambda$, 0.00-0.11). In MgB$_2$ the open $\sigma$ cylinders
carry the strong coupling to the boron bond-stretching
modes~\cite{nagamatsu2001,kortus2001,choi2002}. Of the metals with a
DFPT-predicted $T_c$ above 20~K in Figure~2(d), MoN, ZrN, and VC have large
connected sheets, high $N(\EF)$ (0.56, 0.41, 0.59
states\,eV$^{-1}$atom$^{-1}$), and $\lambda = 1.37$, 0.96, and 2.33, whereas
MgB$_2$ has a low $N(\EF)$ (0.24) and $\lambda=0.70$ from high-frequency
boron modes ($\omega_{\log}\approx850$~K).

\textit{Quasi-two-dimensional and heavy-electron metals.} 6,326 metals
(1,078 experimentally known) have only tube or slab sheets; they have lower
$N(\EF)$ than the 16,243 metals with a network sheet
[Figure~\ref{fig:usecases}(c)] and are candidates for anisotropic transport
and density waves~\cite{gruner1988,johannes2008,mackenzie2003}. The 526
metals above the 95th percentile of $N(\EF)$ and below the 5th percentile
of $v_F$ [Figure~\ref{fig:descriptors}(b); 210 experimentally known] are
heavy-electron candidates. They are
dominated by Pu and Np compounds with narrow $5f$ bands, but also include
$3d$ fluorides that are Mott insulators in reality~\cite{imada1998}, so
such lists should be filtered by experimental existence. More generally,
754 FermisurfDB metals (of 10,609 with a TB-mBJ calculation in JARVIS-DFT)
have a nonzero TB-mBJ gap (620 above 0.1~eV) and may be insulators; they can
be identified from the JARVIS-DFT \texttt{mbj\_bandgap} field.

\textit{Machine learning.} Both models use the same random 80/20 split
(31,972 training and 7,994 test metals). ALIGNN~\cite{choudhary2021alignn}
(atomistic line graph network, 4 ALIGNN and 4 graph-convolution layers,
hidden size 256, 8~\AA\ cutoff with 12 neighbours, 300 epochs, with 10\% of
the training set used for validation and the best validation model kept)
predicts $\log_{10}N(\EF)$ with an MAE of 0.15 (MAD 0.31, Spearman 0.81,
$R^2$ 0.62; Figure~\ref{fig:descml}(d-f) of the main text), $\hbar\omega_p$ with 0.46~eV (MAD
1.54~eV, Spearman 0.92, $R^2$ 0.86) and $\log_{10}v_F$ with 0.094 (MAD 0.28,
Spearman 0.91, $R^2$ 0.82). Gradient-boosting models~\cite{pedregosa2011} on
composition-weighted jarvis-tools element descriptors~\cite{choudhary2020}
and simple structural features (atoms per cell, volume per atom, density,
space group, crystal system) give MAEs of 0.18, 0.60~eV and 0.11 (Spearman
0.78, 0.89 and 0.90). The MAD/MAE ratios are thus 2.0, 3.3 and 3.0 for
ALIGNN and 1.7, 2.6 and 2.6 for gradient boosting. Because the split is
random, polymorphs of a composition can fall in both sets. With a split
grouped by reduced formula (28,738 training, 3,196 validation, and 8,032
test metals with 6,074 test formulas absent from training), the ALIGNN
MAEs are 0.17, 0.52~eV and 0.10 (Spearman 0.77, 0.91 and 0.91; MAD/MAE 1.8,
3.0 and 2.8) and the gradient-boosting MAEs are 0.19, 0.63~eV and 0.11
(Spearman 0.75, 0.88 and 0.90), only slightly above those of the random
split. Hybrid language-model and graph-network
models~\cite{li2025hybrid} may improve on these results.

\section{Data record}
\label{app:data}

Table~\ref{tab:fields} lists the main fields of the \texttt{metrics.json}
file of every metal, which also has PNG images of each sheet (colored by
band and by $|\mathbf{v}_F|$), a combined image, and an interactive HTML
view.

\begin{table}[htbp]
\caption{Main fields of the FermisurfDB \texttt{metrics.json} record. Per-sheet
fields are stored in the list \texttt{bands}.}
\label{tab:fields}
\begin{ruledtabular}
\footnotesize
\begin{tabular}{p{0.36\linewidth}p{0.19\linewidth}p{0.33\linewidth}}
Field & Unit & Description \\
\hline
\texttt{jid}, \texttt{formula}, \texttt{reference} & none & JARVIS-DFT identifier, formula, source structure \\
\texttt{source}, \texttt{vasprun} & none & calculation used (OPT-LOPTICS, MAIN-OPTICS, or MAIN-RELAX; prefix
\texttt{backup-} for files from the archived copy) \\
\texttt{code}, \texttt{code\_version} & none & software version that produced the entry \\
\texttt{spin\_mode}, \texttt{magmom} & none, $\mu_B$ & spin channels used, magnetic moment \\
\texttt{efermi\_eV}, \texttt{nelect} & eV, none & Fermi level, number of electrons \\
\texttt{interpolation\_factor}, \texttt{mesh} & none & interpolation factor, interpolated grid \\
\texttt{totals.dos\_EF\_states\_eV\_cell} & states\,eV$^{-1}$cell$^{-1}$ & $N(\EF)$ \\
\texttt{totals.dos\_EF\_states\_eV\_atom} & states\,eV$^{-1}$atom$^{-1}$ & $N(\EF)$ per atom \\
\texttt{totals.gamma\_band\_mJ\_mol\_K2} & mJ\,mol$^{-1}$K$^{-2}$ & bare Sommerfeld coefficient \\
\texttt{totals.plasma\_eV} & eV & isotropic plasma energy \\
\hline
\texttt{band}, \texttt{spin} & none & band index (1-based), spin channel \\
\texttt{type}, \texttt{type\_rule} & none & electron or hole; rule used \\
\texttt{occupied\_fraction}, \texttt{electrons} & none, $e$ & band occupation \\
\texttt{area\_A2}, \texttt{dArea\_dE\_A2\_per\_eV} & \AA$^{-2}$, \AA$^{-2}$eV$^{-1}$ & sheet area and its energy derivative \\
\texttt{dos\_states\_eV\_cell}, \texttt{plasma\_eV} & states\,eV$^{-1}$cell$^{-1}$, eV & sheet contributions \\
\texttt{vF\_mean\_ms}, \texttt{vF\_range\_ms} & m\,s$^{-1}$ & mean and range of the Fermi velocity \\
\texttt{topology} & none & components: volume fraction, wrap rank, genus, center \\
\texttt{dhva} & T, $m_e$ & extremal orbits per field direction: $F$, $m^*$, carrier \\
\hline
\multicolumn{3}{l}{Database index (one row per metal):} \\
\texttt{icsd}, \texttt{formation\_energy}, \texttt{magnetic} & none, eV/atom, none & experimental existence, stability proxy, spin treatment \\
\texttt{max\_class}, \texttt{classes}, \texttt{max\_genus} & none & topology summary of the metal \\
\end{tabular}
\end{ruledtabular}
\end{table}

\end{document}